%% file: main.tex
\documentclass[lettersize,journal]{IEEEtran}

\usepackage{amsmath,amsfonts}
\usepackage{algorithmic}
\usepackage{algorithm}
\usepackage{array}
\usepackage{multirow}
\usepackage{colortbl}
\usepackage{booktabs}
\usepackage[caption=false,font=footnotesize,labelformat=simple]{subfig}

\usepackage{textcomp}
\usepackage{stfloats}
\usepackage{url}
\usepackage{verbatim}
\usepackage{graphicx}
\usepackage{cite}

\usepackage{tikz}
\usetikzlibrary{arrows.meta, decorations.pathreplacing, patterns}
\usepackage{circuitikz}
\usepackage{hyperref}

\definecolor{forestgreen}{rgb}{0.13, 0.55, 0.13}

\definecolor{revisioncolor}{rgb}{0.00, 0.20, 0.70}
\DeclareRobustCommand{\revision}[1]{{\color{black}#1}}
\input{figures/synthetic/aalborg_sic/noisy_bic_only_numbers.tex}

\input{figures/synthetic/aalborg_sic/noise_models_numbers.tex}

\input{figures/synthetic/zhang2024/noisy_case3_numbers.tex}

\input{figures/real/pyrth_order_selection_numbers.tex}

\input{figures/synthetic/zhang2024/noisy_bic_only_numbers.tex}

\begin{document}

\title{Identifiability of Cauer Thermal Networks}

\author{
Erick Schulz,
Christoph Str\"ossner,
and
Christoph Gr\"otzbach

\thanks{\copyright\ 2026 IEEE. Personal use of this material is permitted. Permission from IEEE must be obtained for all other uses, in any current or future media, including reprinting/republishing this material for advertising or promotional purposes, creating new collective works, for resale or redistribution to servers or lists, or reuse of any copyrighted component of this work in other works.}
\thanks{This is the accepted version of an article that will appear in IEEE Transactions on Power Electronics. The final published version will be available at \url{https://doi.org/10.1109/TPEL.2026.3764583}.}
\thanks{E. Schulz, C. Str\"ossner, and C. Gr\"otzbach are with Plexim GmbH, Zurich 8005, Switzerland (e-mail: schulz@plexim.com, stroessner@plexim.com, groetzbach@plexim.com).}}

\markboth{Accepted for publication in IEEE Transactions on Power Electronics. DOI: 10.1109/TPEL.2026.3764583}%
{}

\maketitle

\begin{abstract}
\input{0_abstract.tex}
\end{abstract}


\input{1_introduction.tex}
\input{2_thermal_chains.tex}
\input{3_fitting_impedance_data.tex}
\input{4_identifiability.tex}
\input{5_optimal_layer_count.tex}

\input{6_experiments.tex}
\input{7_conclusion.tex}

\bibliographystyle{IEEEtran}
\bibliography{bibliography}

\begin{IEEEbiographynophoto}{Erick Schulz}
received the B.A. degree in mathematics and computer science and
the M.Sc. degree in applied mathematics from McGill University,
Canada, in 2016 and 2018, respectively.
He received the Ph.D. degree in applied mathematics from ETH
Zurich, Switzerland, in 2022.
Since then, he has been with Plexim GmbH, Zurich, Switzerland.
He is currently Head of Scientific Software Development and a
part-time Lecturer with ETH Zurich.
His areas of interest include numerical methods for differential
equations, scientific computing, and multiphysics simulation.
\end{IEEEbiographynophoto}

\begin{IEEEbiographynophoto}{Christoph Str\"ossner}
received the B.Sc. and M.Sc. degrees from the Department of Mathematics, Technical University of Munich (TUM), Germany, in 2016 and 2018, respectively, and the Ph.D. degree from the Institute of Mathematics, École Polytechnique Fédérale de Lausanne (EPFL), Switzerland, in 2023.
Since 2023, he has been a Scientific Software Developer with Plexim GmbH, Zurich, Switzerland.
His areas of interest include scientific computing, simulation software, and numerical analysis.
\end{IEEEbiographynophoto}

\begin{IEEEbiographynophoto}{Christoph Gr\"otzbach}
received the B.Sc. and M.Sc. degrees in computational science and engineering from the Swiss Federal Institute of Technology Zurich (ETHZ), Switzerland, in 2022 and 2023, respectively. Since 2023, he has been a Scientific Software Developer with Plexim GmbH, Zurich, Switzerland. His areas of interest include scientific computing, numerics, high-performance computing, and machine learning.
\end{IEEEbiographynophoto}

\vfill

\end{document}

%% file: figures/synthetic/aalborg_sic/noisy_bic_only_numbers.tex
\newcommand{\sicBicOnlyTrials}{400}
\newcommand{\sicBicOnlyDeeper}{302}
\newcommand{\sicBicOnlyCatastrophic}{4}
\newcommand{\sicBicOnlyWorstPercent}{82}

%% file: figures/synthetic/aalborg_sic/noise_models_numbers.tex
\newcommand{\sicNoiseGateWorstPercent}{11}

\newcommand{\sicNoiseBicCatastrophicMaxPercent}{44}

%% file: figures/synthetic/zhang2024/noisy_case3_numbers.tex
\newcommand{\zhangCaseThreeTauFirst}{8.3}
\newcommand{\zhangCaseThreeTauSecond}{7.5}
\newcommand{\zhangCaseThreeMoved}{20}

\newcommand{\zhangCaseThreeThroughPowerDeviation}{0.16}

%% file: figures/real/pyrth_order_selection_numbers.tex
\newcommand{\pyrthBicOnlyLayers}{$8$}

\newcommand{\pyrthBicOnlyPoutDeviationMosfetDry}{$35\%$}

%% file: figures/synthetic/zhang2024/noisy_bic_only_numbers.tex
\newcommand{\zhangBicOnlyDeeper}{three}
\newcommand{\zhangBicOnlyLoosenessMin}{2.2}
\newcommand{\zhangBicOnlyLoosenessMax}{3.1}
\newcommand{\zhangBicOnlyWorstPercent}{85}

%% file: 0_abstract.tex
Compact thermal models replace computationally prohibitive
alternatives in electrothermal simulation of power electronic systems.
The Cauer network is particularly attractive because its two-port
topology preserves physical heat flow between material layers and
enables composition of separately characterized subsystems.
However, the inverse problem of inferring its parameters from thermal
impedance data is ill-conditioned.
Thermal diffusion limits how many layers can be resolved
from a step response, \revision{whether the parameters are obtained
by deconvolution, direct fitting, or any other estimation method.}
Models that exceed the resolution limit can fit the impedance
curve well yet contain unphysical capacitances that produce unreliable
\revision{heat-flow} predictions at the boundary.
\revision{We propose using profile likelihood to determine how many
Cauer layers are identifiable from the data.
Expert judgment then enters through interpretable quantities, such
as a tolerance on the confidence intervals of the network values,
rather than through qualitative choices such as the amount of smoothing
or the visual partition of structure functions into sections.
We integrated the profile likelihood test into a fitting algorithm in PLECS and
validated it on synthetic and measured data.}
\revision{The algorithm} selects ladders that reproduce the impedance
curve while also predicting through-power accurately.

%% file: 1_introduction.tex
\section{Introduction}

\IEEEPARstart{C}{ompact} thermal models are standard in electrothermal
simulation of power electronic systems~\cite{Hefner1994, Ammous1999, Maerz2000, Li2026, Sabry2003, Gachovska2015, Gorecki2019},
for which high-fidelity physical models
are computationally prohibitive~\cite{Yun2001, Gerstenmaier2002, Bahman2018}.
RC networks are widely supported by system-level simulation tools such as
PLECS~\cite{plecs_manual}, and are also frequently integrated into
the SPICE models provided by semiconductor manufacturers for
discrete devices and power modules.

The Cauer network is a particularly attractive model because
its ladder structure captures both the heat storage
\emph{within} and the heat flow \emph{between} the layers of a
material stack. Its two-port topology supports chaining of
separately identified subsystems~\cite{Cellier1991, Gerstenmaier2009, An2023}.
For instance, a semiconductor package and a heat sink can be combined with physically meaningful power
exchange at their interface.

\begin{figure}[t]
   \centering
   \input{figures/physical_stack}
   \caption{Material stack of a power module and heat sink.
      The red arrow indicates the dominant 1-D heat flow path from the
      chip junction (J) through \revision{the} case (C) and \revision{the} heat sink (H) to ambient. Dots mark the nodes of the Cauer ladder
      shown in Fig.~\ref{fig:cauer-circuit}.}
   \label{fig:physical-stack}
\end{figure}
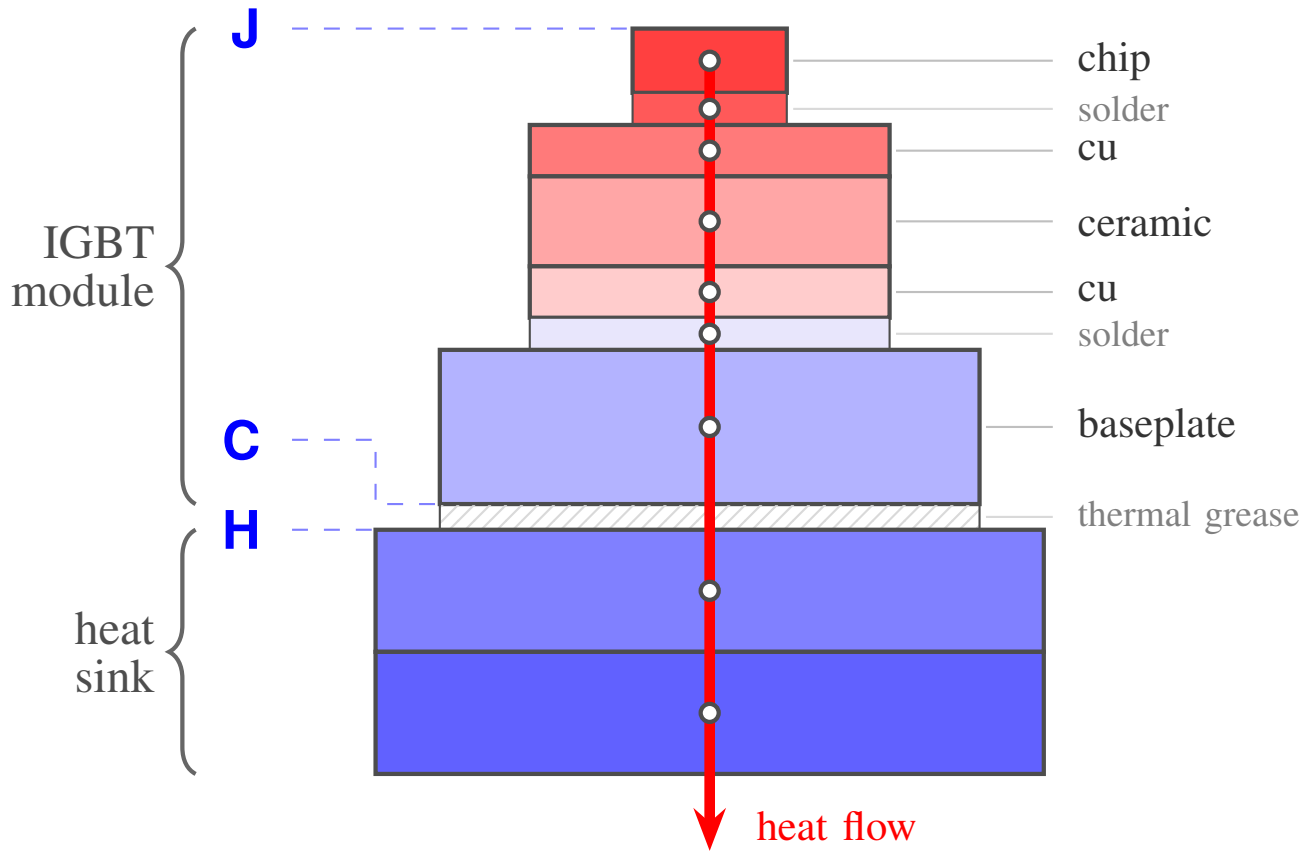

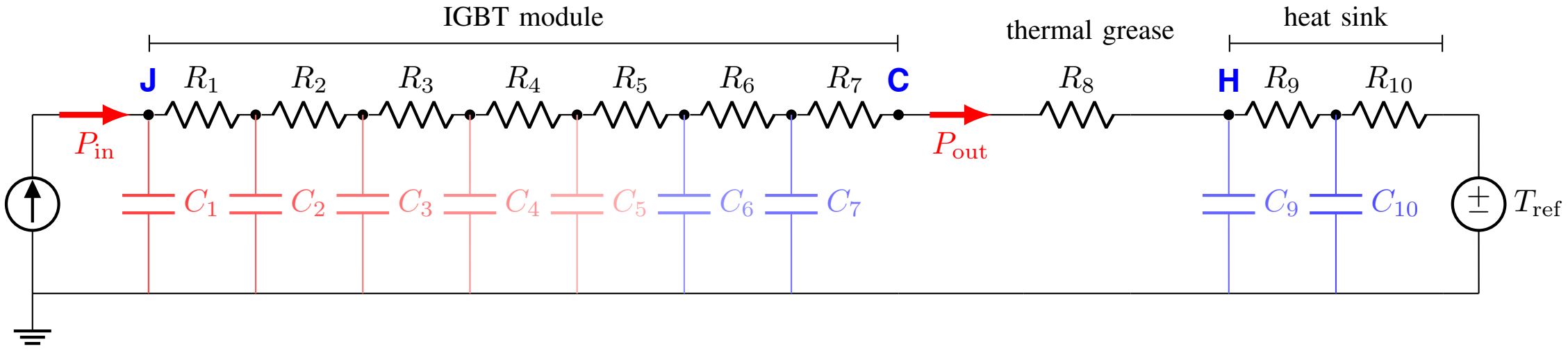
\begin{figure*}[!t]
   \centering
   \input{figures/cauer_circuit}
   \caption{Cauer ladder corresponding to the material stack
      in Fig.~\ref{fig:physical-stack}.
      The IGBT module, thermal grease, and heat sink are modeled as
      separate subsystems combined at their boundary nodes.
      $P_{\mathrm{in}}$ and $P_{\mathrm{out}}$ are physically meaningful
      heat flows entering and leaving the device. They differ during
      transients as heat is stored in the intermediate capacitors.}
   \label{fig:cauer-circuit}
\end{figure*}

Fig.~\ref{fig:physical-stack} and Fig.~\ref{fig:cauer-circuit} illustrate
this viewpoint for a representative power module structure.
The dominant heat flow path is partitioned into approximately
isothermal regions, each contributing a lumped thermal capacitance,
with thermal resistances modeling conduction between adjacent regions.
Material interfaces are natural partition boundaries, although a
single material may require multiple \revision{Cauer layers} when its
internal temperature gradient is significant, as shown
for the heat sink.

\revision{The internal geometry and material properties of devices are rarely
disclosed by semiconductor manufacturers.}
In practice, the Cauer ladder is reconstructed from the
transient thermal impedance
\begin{equation}
   Z_{\mathrm{th}}(t) = \frac{T(t) - T_{\mathrm{ref}}}{P_{\mathrm{in}}},
   \label{eq:zth-def}
\end{equation}
where $P_{\mathrm{in}}$ denotes an applied step in dissipated
power~\cite{Szekely1997, Skibinski1991, Luo2004, Schweitzer2011}.
Response curves are typically obtained from manufacturer datasheets, measurements~\revision{\cite{Schweitzer2011, Zheng2020, Fukunaga2026}}, or high-fidelity simulations \revision{when the geometry is known}~\cite{Chen2021, Yang2022}.

Unfortunately, the underlying inverse heat conduction problem is
ill-posed~\cite{Engl1996, Beck1985}. Thermal diffusion blurs the signatures of individual
layers in the boundary response, limiting how many can be resolved.
An important consequence, which remains unaddressed in the
literature, is that the data may support fewer Cauer layers than
are suggested by the fine-scale physical structure of the device.
Accordingly, the problem is not only to estimate Cauer parameters,
but also to determine the maximal model order for which those
parameters remain identifiable.
A parameter is \emph{identifiable} if its value is
constrained by the data within the noise and precision
limits of measurement~\cite{Raue2009, Wieland2021}. The same
definition applies when the input is a simulation trace, with solver
precision and sampling resolution in place of the
empirical uncertainty.

In this paper, we propose a method that addresses this problem.
\revision{We fit Cauer networks with an increasing number of layers
to the impedance and check whether the parameters of each network are
identifiable.
We use a test based on profile likelihood~\cite{Raue2009, Kreutz2013,
Simpson2023, Maiwald2016}, a statistical technique established in
systems biology for the practical identifiability analysis of
dynamical models.
A network whose parameters fail the test has more layers than the
data support, even if it fits the impedance well.
Among the identifiable networks, we select the one with the lowest
Bayesian information criterion (BIC)~\cite{Schwarz1978}.}

\revision{Our algorithm implements the method with design choices that
we found reliable in practice.
We calibrate the confidence threshold of the profile likelihood test
by bootstrapping the residuals of the fit~\cite{Mammen1993}.
For the optimization,} we introduce a \revision{parameterization}
that reduces spurious local minima and ensures that every
converged fit \revision{yields a Cauer ladder with positive
resistances and capacitances}.
\revision{The change of variables adapts techniques from machine
learning and Bayesian statistics~\cite{Goodfellow2016, Stan2025}
that, to our knowledge, have not been used to fit thermal networks.}

The \revision{algorithm} is implemented in PLECS. It is validated on
measured thermal data and
benchmarks produced from independently published Cauer ladders.
As a representative example, we study a \revision{seven-layer Cauer
network whose parameters were theoretically calculated from the
material stack of an IGBT power module~\cite{Ma2016}.
One of its modes has a negligibly small residue.}
Our method correctly detects
that only six layers are identifiable
from the impedance curve.
Exceeding that number produces phantom layers that underestimate \revision{the}
through-power response, while falling short yields models that
overestimate it.
\revision{In this example, the six-layer network also has the lowest
BIC, but this need not be the case, especially on noisy data.
When we add noise extracted from a measured trace to the impedances of
four published Cauer ladders~\cite{Zhang2024}, the network with the
lowest BIC has one layer too many for \zhangBicOnlyDeeper{} of them.
The profile likelihood test rejects these networks, whose
through-power deviates from that of the true ladder by up to
$\zhangBicOnlyWorstPercent\%$ of the applied power.}

\section{\revision{Related Work}}

\revision{
Physics-based models require the internal geometry and material properties of the device.
They compute the Cauer ladder directly from the material stack, as illustrated in Fig.~\ref{fig:physical-stack} and Fig.~\ref{fig:cauer-circuit}~\cite{Wang2016}.
Cauer layers model material sections, with resistances and capacitances computed from thickness, cross-sectional area, thermal conductivity, and heat capacity.
Wang et al.~\cite{Wang2016} proposed choosing the number of layers per section from a bound on the lumped-capacitance approximation error.
A finite-difference discretization of the 1-D heat equation also yields a ladder of this form~\cite{Hefner1994, Ammous1999}.
Extended networks account for lateral heat flux under a low convective heat transfer coefficient~\cite{Xiang2026} and for thermal coupling between neighboring chips~\cite{Yuan2020, Zhang2026, Li2018b, Ye2026, Liu2026}.}

\revision{
Alternatively, model order reduction projects a detailed finite-element model of the device onto a low-dimensional subspace~\cite{Antoulas2005, Benner2015, Kameari2018}.
Proper orthogonal decomposition (POD) extracts the subspace from simulated snapshots of the temperature field.
POD with Galerkin projection has been applied to 1-D and 2-D models of electronic packages~\cite{Raghupathy2010} and to 3-D models of power devices~\cite{Zhao2024, Zhao2025}.
Other reductions use Krylov subspace methods~\cite{Codecasa2003, Evans2013, Catalano2018, Hassan2025, Yin2026} or balanced truncation~\cite{Entzminger2024, Hickisch2025}.
The reduced models reproduce the thermal response at their ports, but their states are coordinates in the projection basis and do not correspond to temperatures in the device~\cite{Zhao2024, DiNapoli2017}.
Structure-preserving reductions instead retain physical temperatures at the boundary nodes~\cite{Codecasa2018} or at aggregated nodes~\cite{Deng2014}.
The order can be chosen based on the energy content of the POD modes~\cite{Zhao2024}, the Hankel singular values~\cite{Entzminger2024}, or the approximation error~\cite{Yin2026, Koenigseder2026}.
}

\revision{Without a detailed model, the Cauer network is identified from the impedance.
The maximum number of layers the data support} is independent of the estimation method.
Known difficulties of conventional approaches reflect this. Widely used
in practice, network identification by deconvolution (NID) leaves
\revision{the number of physical layers} to expert interpretation of
the structure function~\revision{\cite{Szekely1997, PoppeParry2018, Codecasa2005a}}, with no quantitative
criterion to distinguish data-supported modes from regularization
artifacts~\revision{\cite{Zhang2024}}.
\revision{Layer boundaries are read off the extrema of the differential structure function~\cite{Liu2026b} or the bifurcation points of the cumulative structure function~\cite{Wang2024b}.}
Deconvolution is ill-posed, with the spectrum depending sensitively
on the chosen regularization~\revision{\cite{Hansen1998, Zhang2024,
Ziegeler2021a}}.
In direct fitting, naive optimization can converge to spurious
local minima that fit the data well but yield unphysical
Cauer parameters.
\revision{The order is often fixed in advance~\cite{Zhu2026, Zheng2020, Geng2026}}, but
ultimately, how many layers a Cauer model should have, and whether
the parameters of a candidate model are identifiable, are
questions the data must answer, not a free modeling
choice~\cite{Santoni2024, Rouchier2018}.
Without established tools to validate confidence in parameters,
unphysical thermal chains are routinely distributed across the industry.

%% file: figures/physical_stack.tex
\begin{tikzpicture}[
      scale=0.85,
      every node/.style={font=\footnotesize},
      mat_label/.style={font=\footnotesize, anchor=west, black!80},
      brace_label/.style={font=\small, black!70, align=right},
      ndot/.style={circle, fill=white, draw=black!70, thick, inner sep=1.2pt}
   ]

   \fill[red!75, draw=black!70, thick]
   (-0.6, -0.4) rectangle (0.6, 0.1);
   \fill[red!65, draw=black!70, thin]
   (-0.6, -0.65) rectangle (0.6, -0.4);
   \fill[red!52, draw=black!70, thick]
   (-1.4, -1.05) rectangle (1.4, -0.65);
   \fill[red!35, draw=black!70, thick]
   (-1.4, -1.75) rectangle (1.4, -1.05);
   \fill[red!20, draw=black!70, thick]
   (-1.4, -2.15) rectangle (1.4, -1.75);
   \fill[red!10!blue!10, draw=black!70, thin]
   (-1.4, -2.4) rectangle (1.4, -2.15);
   \fill[blue!30, draw=black!70, thick]
   (-2.1, -3.6) rectangle (2.1, -2.4);
   \fill[blue!42, draw=black!70, thin, pattern=north east lines,
      pattern color=black!15]
   (-2.1, -3.8) rectangle (2.1, -3.6);
   \fill[blue!50, draw=black!70, thick]
   (-2.6, -4.75) rectangle (2.6, -3.8);
   \fill[blue!62, draw=black!70, thick]
   (-2.6, -5.7) rectangle (2.6, -4.75);

   \pgfmathsetmacro{\lblx}{2.72}
   \node[mat_label] at (\lblx, -0.15)    {chip};
   \draw[thin, black!25] (0.65, -0.15) -- (\lblx-0.05, -0.15);
   \node[mat_label, font=\scriptsize, black!50] at (\lblx, -0.525) {solder};
   \draw[thin, black!15] (0.65, -0.525) -- (\lblx-0.05, -0.525);
   \node[mat_label] at (\lblx, -0.85)    {cu};
   \draw[thin, black!25] (1.45, -0.85) -- (\lblx-0.05, -0.85);
   \node[mat_label] at (\lblx, -1.4)     {ceramic};
   \draw[thin, black!25] (1.45, -1.4) -- (\lblx-0.05, -1.4);
   \node[mat_label] at (\lblx, -1.95)    {cu};
   \draw[thin, black!25] (1.45, -1.95) -- (\lblx-0.05, -1.95);
   \node[mat_label, font=\scriptsize, black!50] at (\lblx, -2.275) {solder};
   \draw[thin, black!15] (1.45, -2.275) -- (\lblx-0.05, -2.275);
   \node[mat_label] at (\lblx, -3.0)     {baseplate};
   \draw[thin, black!25] (2.15, -3.0) -- (\lblx-0.05, -3.0);
   \node[mat_label, font=\scriptsize, black!50] at (\lblx, -3.7) {thermal grease};
   \draw[thin, black!15] (2.15, -3.7) -- (\lblx-0.05, -3.7);

   \draw[line width=2pt, red, -{Stealth[length=8pt, width=6pt]}]
   (0, -0.15) -- (0, -6.3);
   \node[red, font=\footnotesize, anchor=west] at (0.22, -6.1) {heat flow};

   \node[ndot] at (0, -0.15)   {};
   \node[ndot] at (0, -0.525)  {};
   \node[ndot] at (0, -0.85)   {};
   \node[ndot] at (0, -1.4)    {};
   \node[ndot] at (0, -1.95)   {};
   \node[ndot] at (0, -2.275)  {};
   \node[ndot] at (0, -3.0)    {};
   \node[ndot] at (0, -4.275)  {};
   \node[ndot] at (0, -5.225)  {};

   \node[blue, font=\bfseries\sffamily, anchor=east] at (-3.35, 0.1)   {J};
   \draw[thin, blue!50, dashed] (-3.25, 0.1) -- (-0.6, 0.1);
   \node[blue, font=\bfseries\sffamily, anchor=east] at (-3.35, -3.1) {C};
   \draw[thin, blue!50, dashed] (-3.25, -3.1) -- (-2.6, -3.1) -- (-2.6, -3.6) -- (-2.1, -3.6);
   \node[blue, font=\bfseries\sffamily, anchor=east] at (-3.35, -3.8) {H};
   \draw[thin, blue!50, dashed] (-3.25, -3.8) -- (-2.6, -3.8);

   \begin{scope}[xshift=-4.0cm]
      \draw[decorate, decoration={brace, amplitude=5pt, mirror}, thick, black!60]
      (0, 0.1) -- (0, -3.6)
      node[midway, left=4pt, brace_label] {IGBT\\[-1pt]module};
      \draw[decorate, decoration={brace, amplitude=5pt, mirror}, thick, black!60]
      (0, -3.8) -- (0, -5.7)
      node[midway, left=4pt, brace_label] {heat\\[-1pt]sink};
   \end{scope}

\end{tikzpicture}

%% file: figures/cauer_circuit.tex
\begin{circuitikz}[american, scale=0.85, transform shape]
   \ctikzset{resistors/scale=0.7, capacitors/scale=0.7, sources/scale=0.7}
   \tikzstyle{node_label} = [blue, font=\bfseries\sffamily]
   \tikzstyle{bracket_text} = [font=\small]
   \tikzstyle{jdot} = [circle, fill, inner sep=1.2pt]

   \begin{scope}[shift={(0,0)}]
      \draw (0,0) node[ground] {} -- (9.7,0);
      \draw (0,0) to[isource] (0,2) coordinate (J);

      \draw (J) -- (1.3,2);
      \draw[red, -latex, ultra thick] (0.3,2) -- (1.1,2);
      \node[red, anchor=north, yshift=-2pt] at (0.7, 2)
         {$P_{\mathrm{in}}$};

      \draw (1.3,2) node[jdot,
         label={[node_label, yshift=2pt]above:J}] (n1) {};
      \draw[red!75] (n1) to[C, l=$C_{1}$, color=red!75] (1.3,0);
      \draw (n1) to[R, l=$R_{1}$] (2.5,2)
      node[jdot] (n2) {};
      \draw[red!65] (2.5,2) to[C, l=$C_{2}$, color=red!65] (2.5,0);
      \draw (n2) to[R, l=$R_{2}$] (3.7,2)
      node[jdot] (n3) {};
      \draw[red!55] (3.7,2) to[C, l=$C_{3}$, color=red!55] (3.7,0);
      \draw (n3) to[R, l=$R_{3}$] (4.9,2)
      node[jdot] (n4) {};
      \draw[red!45] (4.9,2) to[C, l=$C_{4}$, color=red!45] (4.9,0);
      \draw (n4) to[R, l=$R_{4}$] (6.1,2)
      node[jdot] (n5) {};
      \draw[red!35] (6.1,2) to[C, l=$C_{5}$, color=red!35] (6.1,0);
      \draw (n5) to[R, l=$R_{5}$] (7.3,2)
      node[jdot] (n6) {};
      \draw[blue!45] (7.3,2) to[C, l=$C_{6}$, color=blue!45] (7.3,0);
      \draw (n6) to[R, l=$R_{6}$] (8.5,2)
      node[jdot] (n7) {};
      \draw[blue!55] (8.5,2) to[C, l=$C_{7}$, color=blue!55] (8.5,0);
      \draw (n7) to[R, l=$R_{7}$] (9.7,2)
      node[jdot, label={[node_label, yshift=2pt]above:C}] (nC) {};
   \end{scope}

   \draw (9.7, 2) -- (11.1, 2);
   \draw (9.7, 0) -- (11.1, 0);
   \draw[red, -latex, ultra thick] (10.05, 2) -- (10.75, 2);
   \node[red, anchor=north, yshift=-2pt] at (10.4, 2) {$P_{\mathrm{out}}$};

   \begin{scope}[shift={(1.4,0)}]
      \draw (9.7,0) -- (10.9,0);
      \draw (9.7,2) to[R, l=$R_{8}$] (10.9,2);
   \end{scope}

   \draw (12.3, 2) -- (13.4, 2);
   \draw (12.3, 0) -- (13.4, 0);

   \begin{scope}[shift={(3.7,0)}]
      \draw (9.7,0) -- (12.1,0);
      \draw (9.7,2) node[jdot,
         label={[node_label, yshift=2pt]above:H}] (nH) {};
      \draw[blue!60] (nH) to[C, l=$C_{9}$, color=blue!60] (9.7,0);
      \draw (nH) to[R, l=$R_{9}$] (10.9,2)
      node[jdot] (nH2) {};
      \draw[blue!70] (10.9,2) to[C, l=$C_{10}$, color=blue!70] (10.9,0);
      \draw (nH2) to[R, l=$R_{10}$] (12.1,2) node (end) {};
   \end{scope}

   \draw (15.8, 2) -- (16.2, 2);
   \draw (15.8, 0) -- (16.2, 0);

   \draw (16.2, 0) to[V, l_=$T_{\mathrm{ref}}$, invert] (16.2, 2);

   \begin{scope}[shift={(0,2.8)}]
      \draw[|-|] (1.3,0) -- (9.7,0)
      node[midway, above, yshift=2pt, bracket_text] {IGBT module};
      \node[bracket_text] at (11.85, 0.12) {thermal grease};
      \draw[|-|] (13.4,0) -- (15.8,0)
      node[midway, above, yshift=2pt, bracket_text] {heat sink};
   \end{scope}
\end{circuitikz}

%% file: 2_thermal_chains.tex
\section{Thermal Networks}

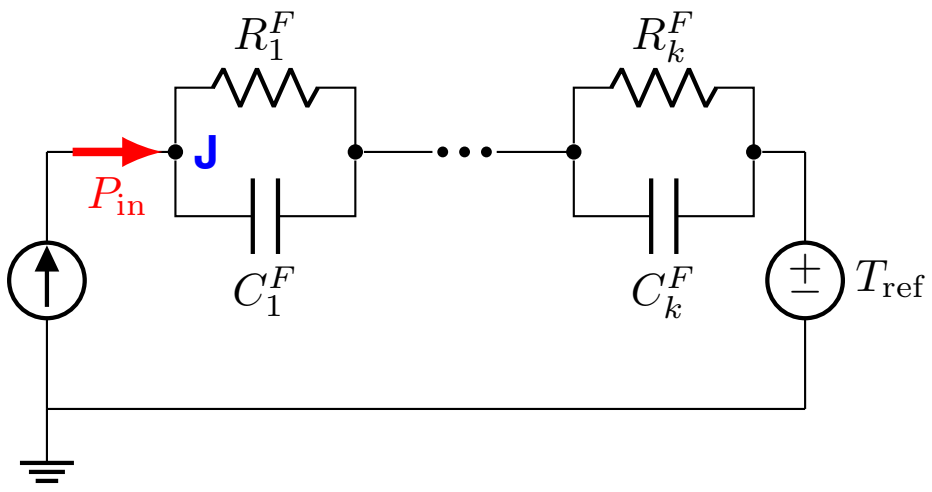
\begin{figure}
  \centering
  \input{figures/foster_circuit}
  \caption{
  Foster network representing the transient thermal
  impedance between node J and the reference temperature.
  In contrast to the Cauer model in Fig.~\ref{fig:cauer-circuit},
  the capacitor and the resistor in each layer are in \emph{parallel},
  so the outflowing current through each node is equal
  to $P_{\mathrm{in}}$. Consequently, this topology cannot model the
  through-power response of the device.
  }
  \label{fig:foster-circuit}
\end{figure}

We approximate a driving-point thermal impedance by a rational function that
admits both a Cauer and a Foster network representation
(Figs.~\ref{fig:cauer-circuit} and~\ref{fig:foster-circuit}).
Either form can be algebraically converted into the other.
While we ultimately want to recover the physically meaningful
Cauer topology, we can first fit the more tractable Foster form.

\subsection{Cauer Networks}

A Cauer ladder is a spatial discretization of the 1-D
heat equation, with current standing for heat flow and voltage for temperature.
Each \emph{layer} pairs a series resistor with a grounded capacitor and represents
a material region of a stack such as in Fig.~\ref{fig:physical-stack}.
Under this analogy, Ohm's law across each resistor becomes Fourier's law of
conduction, and Kirchhoff's current law at each node is the local energy balance that
charges the thermal capacitors.
Grounding the capacitors makes the ladder a two-port network with
distinct input and output ports. Its through-power $P_{\mathrm{out}}$ models the heat flow leaving the device,
lagging $P_{\mathrm{in}}$ while the intermediate capacitors
charge~\cite{Gerstenmaier2009}.

A ladder with $k$ layers realizes the thermal impedance as the
continued-fraction expansion
\begin{equation}
   Z^C_k(s)
   =
   \cfrac{1}{sC_1 +
      \cfrac{1}{R_1 +
         \cfrac{1}{\ddots\, +
            \cfrac{1}{sC_k + \cfrac{1}{R_k}}}}},
   \label{eq:cauer-s}
\end{equation}
where $C_i$ and $R_i$ are the capacitances and resistances of the Cauer network.

Since the rational function $Z^C_k(s)$ is of order $k$, its transient response is a
sum of $k$ exponential modes whose decay rates are the magnitudes of its poles. These poles are the
eigenvalues of the ladder's state-space matrix, each a function of all $2k$ parameters.
Fitting the ladder directly would therefore mean differentiating through this
eigenvalue problem. The Foster network avoids it by taking the poles as explicit
parameters.

\subsection{Foster Networks}

The Foster network is the diagonal form of the same impedance~\cite{VanValkenburg1960}. Expanding
\eqref{eq:cauer-s} into partial fractions gives
\begin{equation}
   Z^F_k(s) = \sum_{i=1}^{k} \frac{R^F_i}{1 + s\tau_i},
   \label{eq:foster-s}
\end{equation}
where $R^F_i$ and $C^F_i$ are the resistances and capacitances of the Foster
network and $\tau_i = R^F_i C^F_i$ are its time constants.
The time constants are the negative reciprocals of the poles, and the
residues $R^F_i$ weight the corresponding modes.

In the time domain, the partial fractions become a sum of exponentials,
\begin{equation}
   Z^F_k(t) = \sum_{i=1}^{k} R^F_i \left(1 - e^{-t/\tau_i}\right),
      \label{eq:foster-t}
\end{equation}
with one independent term per pole, each corresponding to a single eigenmode of the
thermal system.
The response and its derivatives with respect to
$(R^F_i, \tau_i)$ are elementary, so these coordinates are well suited to the
nonlinear least-squares fit of Section~\ref{sec:fitting-impedance-data}.

The diagonal form comes at a price. Because the exponential terms commute, any
reordering of the $(R^F_i, \tau_i)$ pairs leaves the impedance unchanged, so
the Foster layers have no spatial location in the device. A real material
stack, by contrast, has an unambiguous spatial order and a corresponding
through-power profile. Moreover, where the Cauer ladder grounds every capacitor, the
Foster network places each resistor-capacitor pair in parallel on a
single series path. Kirchhoff's current law then forces $P_{\mathrm{in}}(t)$ to
equal the current through $T_{\mathrm{ref}}$ at every instant, so the network cannot represent heat flow
through a material stack.
As a consequence, independently characterized Foster networks
cannot be composed into a larger thermal system.

In the diagonal form, however, the contribution of each mode to the impedance
is made explicit.
The residues $R^F_i$ can span many orders of magnitude, and a residue may be
so small that its mode contributes less to $Z^F_k(t)$ than the noise in the
data. The seven-layer IGBT model studied in Section~\ref{sec:experiments} is an
extreme example. The weakest residue of its exact Foster equivalent sits at the
level of double-precision roundoff, so \revision{its impedance supports at most
six identifiable Cauer layers} even before any noise is considered.

\subsection{Foster-to-Cauer Conversion} \label{sec:foster-to-cauer}

Both deconvolution and nonlinear fitting typically produce Foster parameters
as an intermediate result.
Conversion to the Cauer network then expands the impedance $Z^F_k(s)$ into the
continued fraction~\eqref{eq:cauer-s}, whose coefficients are the ladder
elements $C_i$ and $R_i$.
In exact arithmetic the conversion is lossless.
Positive Foster and Cauer networks realize exactly the
same impedances~\cite{VanValkenburg1960}.
Restricting the fit to positive Foster parameters thus confines the
search to exactly the space of physically meaningful Cauer ladders.
The reparameterization of Section~\ref{sec:fitting-impedance-data} guarantees
positivity.

The conversion is notoriously ill-conditioned.
In floating-point arithmetic, small perturbations of the Foster parameters are amplified into large variations
in the deep Cauer layers located far from the input port.
The most common symptom is an unphysically large capacitance.
In the worst cases, negative Cauer parameters can even be obtained.
Several realization strategies handle this sensitivity differently, including
classical polynomial deflation via modified Euclidean
algorithms~\cite{Guillemin1957}, matrix
transformations~\cite{Hwang1984, Ziegeler2024}, and direct algebraic methods based on
the Routh--Hurwitz array~\cite{Chen1969}.

\revision{For our algorithm, the choice among these strategies is not critical,
because we calibrate the confidence threshold of the profile likelihood test
with a noise floor that grows with the condition number of the conversion
(Section~\ref{sec:bootstrapped-threshold}).}
A fit whose deep layers cannot be extracted reliably is rejected as
unidentifiable.
\revision{We therefore adopt the classical continued-fraction recurrences
of~\cite{VanValkenburg1960}.
Their closed form is readily differentiable, which is advantageous for
the gradient-based re-fits of Section~\ref{sec:identifiability}.}

\subsection{\revision{Through-Power in Chained Networks}}
\label{sec:coupling}

\begin{figure}[!tb]
\centering
\includegraphics{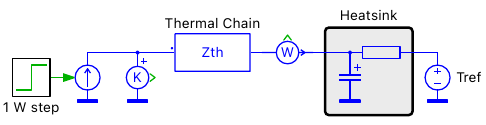}
\caption{\revision{PLECS model feeding a power step into a thermal
chain connected to a heat sink.}}
\label{fig:coupled-chain-schematic}
\end{figure}

\begin{figure}[!t]
\centering
\includegraphics[width=\columnwidth]{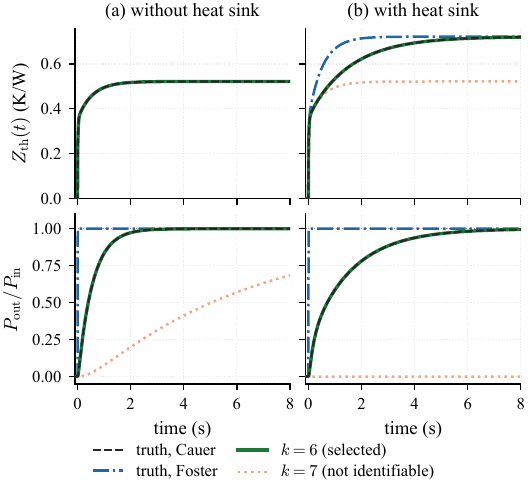}
\caption{\revision{Junction temperature rise per watt
$Z_{\mathrm{th}}(t)$ (top) and through-power response
$P_{\mathrm{out}}/P_{\mathrm{in}}$ (bottom) of the SiC MOSFET networks
in the circuit of Fig.~\ref{fig:coupled-chain-schematic}, (a) without
and (b) with a heat sink of $0.2\,\mathrm{K/W}$ and
$2.5\,\mathrm{J/K}$.}}
\label{fig:sic_coupling}
\end{figure}

\revision{
Networks with the same impedance can predict different temperatures
once they are chained with other subsystems.
In the combined network of Fig.~\ref{fig:cauer-circuit},
the junction temperature depends on the through-power
$P_{\mathrm{out}}$ that the IGBT module passes to the thermal grease
and the heat sink.

We demonstrate this by simulating the circuit of
Fig.~\ref{fig:coupled-chain-schematic} with four different thermal chains.
The first two are the seven-layer Cauer ladder of a SiC
MOSFET~\cite{Chen2021} and its exact Foster equivalent.
The other two are networks with six and seven layers that
Section~\ref{sec:recover_noisy} fits to the impedance of this ladder
with added noise.
The seven-layer fit ends in a spurious layer with a small resistance
$R_7$ and an unphysically large capacitance $C_7$.
Fig.~\ref{fig:sic_coupling} shows the simulated junction temperatures
and through-power responses.
}

\revision{
We first remove the heat sink and connect each network directly to
ambient temperature.
As expected, the four networks then yield the same junction
temperature, but their through-power responses differ.
In the Foster network, $P_{\mathrm{out}}$ equals $P_{\mathrm{in}}$ at
every instant.
The spurious capacitance $C_7$ delays the through-power of the
seven-layer fit by several seconds.
Only the six-layer fit tracks the true ladder.
}

\revision{
We then connect each network to the heat sink.
The Foster network warms the heat sink too early and overestimates
$Z_{\mathrm{th}}(t)$ by up to $0.13\,\mathrm{K/W}$.
In the seven-layer fit, the capacitance $C_7$ absorbs the heat flow
before it reaches the heat sink.
The heat sink stays near ambient temperature for hours, so the
seven-layer fit underestimates $Z_{\mathrm{th}}(t)$ by the heat-sink
resistance.
Only the six-layer fit reproduces the junction temperature of the
true ladder.
}

\revision{
This example shows two problems that motivate our study.
First, Foster networks cannot be used to simulate chained thermal
subsystems.
Second, converting a Foster fit into a Cauer network does not
guarantee an accurate simulation, even if the fit reproduces the
impedance.
Identifiability of the Cauer parameters increases our confidence that
the predicted through-power is physical.
On the noisy data of Section~\ref{sec:recover_noisy}, our algorithm
rejects the seven-layer fit and selects the six-layer one.
}

%% file: figures/foster_circuit.tex
\begin{circuitikz}[american, scale=0.85, transform shape]
   \ctikzset{resistors/scale=0.7, capacitors/scale=0.7, sources/scale=0.7}
   \tikzstyle{node_label} = [blue, font=\bfseries\sffamily]
   \tikzstyle{jdot} = [circle, fill, inner sep=1.2pt]

   \draw (0,0) node[ground] {} -- (5.9,0);

   \draw (0,0) to[isource] (0,2) coordinate (J);
   \draw (J) -- (1.0,2);
   \draw[red, -latex, ultra thick] (0.2,2) -- (0.9,2);
   \node[red, anchor=north, yshift=-2pt] at (0.55, 2) {$P_{\mathrm{in}}$};

   \draw (1.0,2) node[jdot,
      label={[node_label, inner sep=2pt]right:J}] (b1l) {};
   \draw (b1l) -- (1.0,2.5) to[R, l=$R^F_1$] (2.4,2.5) -- (2.4,2)
   node[jdot] (b1r) {};
   \draw (b1l) -- (1.0,1.5) to[C, l_=$C^F_1$] (2.4,1.5) -- (b1r);
   \draw (b1r) -- (3.0,2);

   \foreach \x in {3.08, 3.25, 3.42}
      \fill (\x, 2) circle (1.2pt);

   \draw (3.5,2) -- (4.1,2) node[jdot] (bkl) {};
   \draw (bkl) -- (4.1,2.5) to[R, l=$R^F_k$] (5.5,2.5) -- (5.5,2)
   node[jdot] (bkr) {};
   \draw (bkl) -- (4.1,1.5) to[C, l_=$C^F_k$] (5.5,1.5) -- (bkr);
   \draw (bkr) -- (5.9,2);

   \draw (5.9,0) to[V, l_=$T_{\mathrm{ref}}$, invert] (5.9,2);
\end{circuitikz}

%% file: 3_fitting_impedance_data.tex
\section{Fitting Impedance Data} \label{sec:fitting-impedance-data}

In this section, we cast the fit of a Foster network to impedance
data as an unconstrained nonlinear least-squares problem.
\revision{The parameterization and solver presented are
design choices.}
The data are a list of sample pairs $(t_j, z_j)$, where each $z_j$ is the
value of the thermal impedance~\eqref{eq:zth-def} at time $t_j$,
possibly perturbed by noise.

\revision{We assume that the total thermal resistance $R_{\mathrm{total}}$
is known.
Otherwise, we estimate it from the steady state of the data,
which we locate with a preliminary fit and a Mann--Kendall trend
test~\cite{Mann1945,Kendall1948}.
The estimate requires the impedance to settle within the time span of
the data.}

For a given number of layers $k$, the Foster parameters
$(R^F_1, \tau_1), \dots, (R^F_k, \tau_k)$ determine the model response
$Z^F_k$ of~\eqref{eq:foster-t}.
We measure the misfit of the model to the data by the loss
\begin{equation}
   \mathcal{L} = \sum_j
   \biggl(\frac{z_j - Z^F_k(t_j)}{R_{\mathrm{total}}}\biggr)^2 ,
   \label{eq:foster-loss-function}
\end{equation}
where the normalization makes the loss dimensionless and
comparable across devices.

As stated in Section~\ref{sec:foster-to-cauer}, the fit must keep
every parameter $(R^F_i, \tau_i)$ strictly positive,
so that the continued-fraction expansion returns a Cauer ladder with
positive elements.
Rather than imposing positivity as a constraint on the minimization,
the change of variables defined below builds it directly into the
parameterization.

We define the resistances as
\begin{equation}
   R^F_i = R_{\mathrm{total}}\,
   \frac{e^{\alpha_i}}{\sum_{m=1}^{k} e^{\alpha_m}},
   \qquad i = 1, \dots, k,
   \label{eq:softmax-resistances}
\end{equation}
where $(\alpha_1, \dots, \alpha_{k-1})$ are unconstrained
\emph{logits} and the $k$-th logit is pinned to zero, i.e.,
$\alpha_k = 0$.

The fraction in~\eqref{eq:softmax-resistances} is a
\emph{softmax}~\revision{\cite[Sec.~6.2.2.3]{Goodfellow2016}}, a
map from arbitrary real values to positive shares summing to unity.
The resistances are consequently strictly positive and sum exactly to
$R_{\mathrm{total}}$, so every candidate fit reproduces the steady
state of the data by construction.

Besides positivity, the time constants pose two further challenges.
First, a mode that decays before the first sample or between two
consecutive samples enters the data only through its settled
resistance.
Its time constant can then take any value in the unsampled interval
without affecting the fit.
At worst, the optimizer drives a layer to an arbitrarily small,
unphysical time constant.
Second, any reordering of the $(R^F_i, \tau_i)$ pairs leaves the loss
unchanged, so every minimum reappears in $k!$ permuted copies.

We address these challenges by defining the time constants as
\begin{equation*}
   \tau_i = \tau_{\mathrm{floor}} + \sum_{m=1}^{i} e^{\beta_m},
   \qquad i = 1, \dots, k,
\end{equation*}
where the unconstrained $\beta_m$ are the logarithms of the
increments between consecutive
time constants~\revision{\cite[Sec.~10.7]{Stan2025}}.
The positive increments address the second problem by enforcing the
ordering $\tau_{\mathrm{floor}} < \tau_1 < \tau_2 < \dots < \tau_k$,
which excludes the permuted minima.
The floor addresses the first problem by keeping every time constant
at a value the data can resolve.
We set it to
\begin{equation*}
   \tau_{\mathrm{floor}} = \max\bigl(t_1/10,\; \Delta t_{\min}/2\bigr),
\end{equation*}
where $t_1$ is the time of the first sample and $\Delta t_{\min}$ is
the smallest sampling interval (in the spirit of the
Nyquist--Shannon sampling theorem~\cite{Nyquist1928,Shannon1949}).

Since a mode faster than the floor is indistinguishable from one at
the floor, the bound does not restrict the fit.
No matching ceiling is needed.
A mode slower than the observation window contributes \revision{almost}
nothing to the model response, yet its resistance still counts toward
the sum in~\eqref{eq:softmax-resistances}, so any share assigned to it leaves
the model below the settled data and raises the loss.
Whether a given data set can further distinguish two nearly
coincident time constants is a question of identifiability, which
Section~\ref{sec:identifiability} addresses.

Altogether, we minimize the loss~\eqref{eq:foster-loss-function} over
the $(2k-1)$-dimensional parameter vector
\begin{equation*}
   \theta^F = (\alpha_1, \dots, \alpha_{k-1}, \beta_1, \dots, \beta_k).
\end{equation*}
Every $\theta^F$ encodes a strictly positive Foster network, as
Section~\ref{sec:foster-to-cauer} requires.
Its components are of comparable magnitude, even
when the resistances and time constants they encode span several
decades, which improves the conditioning of the optimization.

We solve the resulting nonlinear least-squares problem with the
Levenberg--Marquardt algorithm~\cite{Levenberg1944, Marquardt1963}, using the implementation
of~\cite{CeresSolver}.
Despite the reparameterization, the loss landscape still has multiple
local minima, corresponding to different assignments of the $k$ modes
to the features of the transient.
We therefore restart the solver from many different initial vectors.

%% file: 4_identifiability.tex
\section{Identifiability} \label{sec:identifiability}

The fit of Section~\ref{sec:fitting-impedance-data} followed by the
conversion of Section~\ref{sec:foster-to-cauer} produces a candidate
Cauer network for a prescribed number of layers $k$.
In this section, we test whether the network is identifiable.

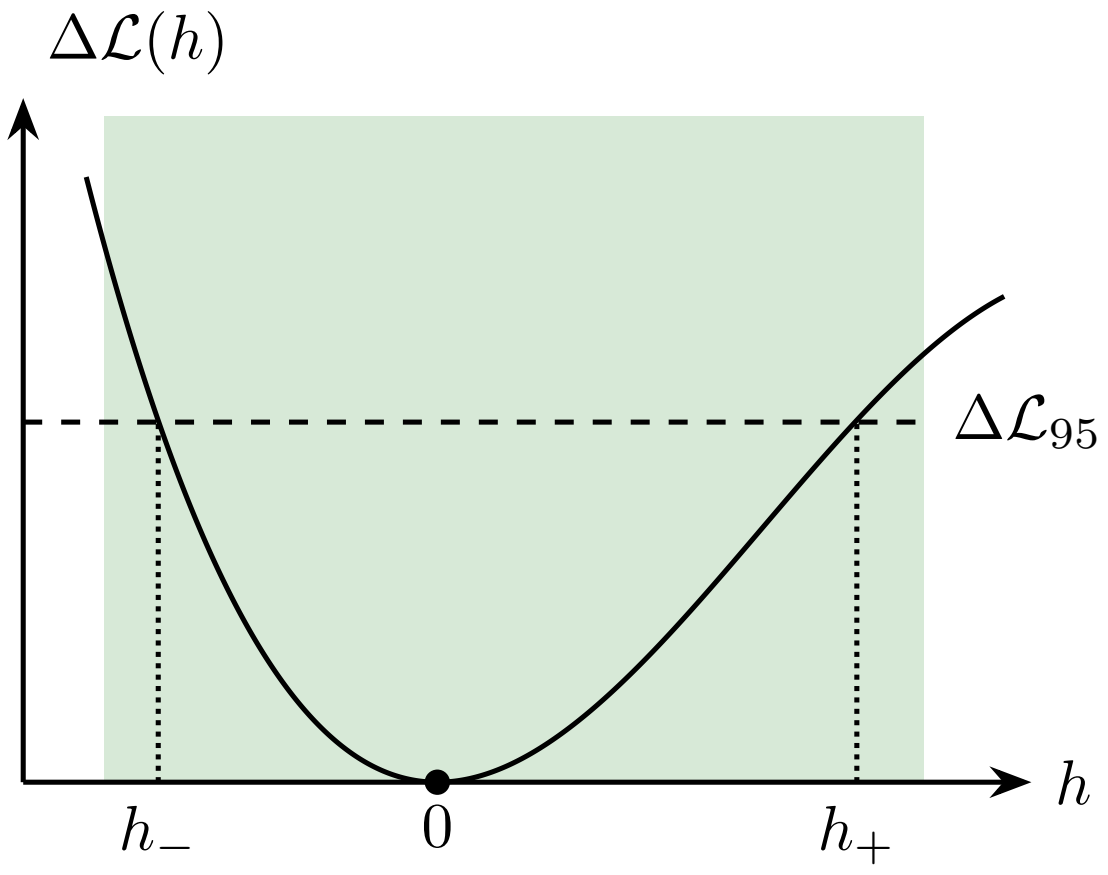
\begin{figure}[t]
   \centering
   \resizebox{0.85\columnwidth}{!}{\input{figures/profile_likelihood_nu}}
   \caption{
   Profile likelihood test \revision{of one parameter}.
   \revision{The parameter is moved by $h$ away from its fitted value.
   The remaining parameters are re-fitted, yielding the profile loss
   increment $\Delta\mathcal{L}(h)$.
   This increment rises until it crosses the threshold
   $\Delta\mathcal{L}_{95}$ at the bounds $h_-$ and $h_+$ of the
   confidence interval.}
   \revision{The parameter} is accepted when both bounds lie inside the
   green tightness window of Section~\ref{sec:identifiable-criteria}.
   }
   \label{fig:profile-likelihood}
\end{figure}

\revision{Given a minimizer $\hat{\theta}^F$ of the
loss~\eqref{eq:foster-loss-function}, we apply the profile likelihood
test~\cite{Raue2009,Kreutz2013,Simpson2023} to each Cauer parameter.
We trace its profile by moving the parameter away from its fitted
value, re-fitting all others, and recording how much the loss rises
(Fig.~\ref{fig:profile-likelihood}).
The confidence interval is the range of values for which the rise
stays below a threshold calibrated to the noise and precision limits
of the data (Section~\ref{sec:bootstrapped-threshold}).}

\revision{Classical profile likelihood only requires the interval to
be bounded~\cite{Raue2009}.
For a Cauer network, this criterion is insufficient.
The bounds can lie arbitrarily far from the fitted value, so a spurious
layer with a small resistance and an unphysically large capacitance
can be accepted (Section~\ref{sec:tolerance_sensitivity}).
We therefore also require the interval to lie inside a tightness
window~\cite{Santoni2024, Rouchier2018}, whose width is an
interpretable engineering tolerance chosen for the application.
The network is identifiable when the interval of every
Cauer parameter is bounded and lies inside the tightness window.
Section~\ref{sec:identifiable-criteria} sets the tolerance so that both
confidence bounds of every resistance and capacitance lie within $30\%$
of the fitted value.
On the two benchmarks of Section~\ref{sec:tolerance_sensitivity},
any tolerance from $25\%$ to $45\%$ selects the same layer counts.}

\subsection{Profile Loss Increment}
The Foster-to-Cauer conversion $q$ of Section~\ref{sec:foster-to-cauer}
is ill-conditioned, so what appears to be a tightly constrained
Foster fit can still leave the deep layers of its
Cauer equivalent loose.
Since we ultimately want to report the Cauer network, and its
parameters are the physical values on which we can
define a principled tightness window,
we profile the Cauer parameters
\begin{equation*}
   \theta^C = q(\theta^F).
\end{equation*}

Since the Cauer parameters are positive and typically span several
decades, we express them in the log coordinates
\begin{equation}
   x(\theta^F) := \log_{10}q(\theta^F),
   \label{eq:log-cauer-coordinates}
\end{equation}
with optimum $\hat{x} = x(\hat{\theta}^F)$.
In these coordinates, tolerances are naturally relative.

\revision{To profile a Cauer parameter, we take $\nu$ as the unit
vector along its log-Cauer
coordinate~\eqref{eq:log-cauer-coordinates}.}
We displace the optimum by $h$ along $\nu$ and let every other
degree of freedom re-adjust.
This constrained re-fit yields the profiled optimum
\begin{equation}
   \label{eq:manifold-optimization-problem}
   \tilde{x}(h)
   = \operatorname*{argmin}_{(x - \hat{x})\cdot \nu = h}
      \mathcal{L}(x) ,
\end{equation}
where $\mathcal{L}(x)$ is the loss~\eqref{eq:foster-loss-function}
expressed in the log-Cauer
coordinates~\eqref{eq:log-cauer-coordinates}.
The profile loss increment
\begin{equation}
   \Delta\mathcal{L}(h)
   = \mathcal{L}\bigl(\tilde{x}(h)\bigr) - \mathcal{L}(\hat{x})
   \label{eq:profile-trace}
\end{equation}
is the rise in loss forced by the displacement.
Sweeping $h$ away from zero in both directions traces the profile
of Fig.~\ref{fig:profile-likelihood}, at the cost of one
constrained re-fit per step.
\revision{The bounds $h_-$ and $h_+$ of the confidence interval are
the displacements at which $\Delta\mathcal{L}(h)$ crosses the
threshold calibrated in Section~\ref{sec:bootstrapped-threshold}.}

Each re-fit optimizes over the Foster parameters, in which the
constraint \revision{defines a curved manifold}.
\revision{Our algorithm solves}~\eqref{eq:manifold-optimization-problem}
with Riemannian Levenberg--Marquardt, optimizing directly on
\revision{this manifold}~\cite{Boumal2023, CeresSolver}.
\revision{Every step needs the derivatives of the profiled Cauer
parameter with respect to $\theta^F$.
We obtain them by differentiating the closed-form recurrences chosen
in Section~\ref{sec:foster-to-cauer}.}

\subsection{Decision Criteria} \label{sec:identifiable-criteria}

\revision{When the confidence interval of every Cauer parameter is
bounded, we call the network statistically
bounded~\cite{Raue2009,Kreutz2013}.}

A bound at $h_\pm$ means the data let
\revision{the profiled resistance or capacitance} drift by a factor
of $10^{|h_\pm|}$.
We call the largest \revision{such factor among all resistances and
capacitances} the \emph{looseness} of the network and require it to
stay below a chosen tolerance, which throughout this paper we set
to $1.3$.
Equivalently, \revision{every confidence interval} must lie inside
the tightness window
\begin{equation} \label{eq:tightness-window}
   [h_-, h_+] \subset (-\log_{10} 1.3,\; \log_{10} 1.3),
\end{equation}
shown as the green band in Fig.~\ref{fig:profile-likelihood} and in
the profile figures of Section~\ref{sec:experiments}.

\subsection{Bootstrapped Threshold} \label{sec:bootstrapped-threshold}

\revision{For independent and identically distributed (i.i.d.)
Gaussian noise and a model linear in its parameters, Wilks's
theorem~\cite{Wilks1938} determines the threshold
$\Delta\mathcal{L}_{95}$.
Since the model is nonlinear, we choose to calibrate the threshold
for each Cauer parameter with a sign-flip wild
bootstrap~\cite{Mammen1993, Liu1988} on the residuals.
The test does not depend on this choice, but the statistical meaning
of its intervals depends on how faithfully the calibration
reproduces the noise of the data.}

Given the model response $\hat{z}_j$ at time $t_j$ and a residual
estimate $r_j$, we generate the bootstrap data
\begin{equation*}
     z_j^{*} = \hat{z}_j \pm r_j + \varepsilon_j,
     \quad
     \varepsilon_j \stackrel{\mathrm{i.i.d.}}{\sim} \mathcal{N}(0, \sigma_{\mathrm{floor}}^2),
\end{equation*}
where the signs are flipped independently at random.

The residuals $r_j$ are shared across the candidate layer counts.
We estimate them once, from the best fit of a preliminary sweep
(Section~\ref{sec:optimal-layer-count}), and center them to zero
mean.
A candidate with too many layers would otherwise overfit the
noise and calibrate its threshold on artificially small residuals.

The noise floor $\sigma_{\mathrm{floor}}$ prevents the threshold
from collapsing to zero for noise-free inputs such as thermal impedance
data generated from FEM simulation.
It combines two precision limits into
\begin{equation*}
   \sigma_{\mathrm{floor}}
   = \max_j \hat{z}_j \cdot \sqrt{\varepsilon_{\mathrm{mach}}/n}
   \cdot
   \max\bigl(1,\,\mathrm{cond}(J_q)\sqrt{\mathrm{tol}}\bigr),
\end{equation*}
where $n$ is the number of samples, $\varepsilon_{\mathrm{mach}}$ the
machine epsilon, and $\mathrm{tol}$ the relative tolerance at
which the optimizer stops.
The first factor is the classical half-precision rule for
numerical differences~\cite{Gill1981} applied to the loss.
It is the smallest data perturbation whose effect stands out
against the rounding error of the loss evaluation.
The second widens the floor when the Jacobian
$J_q = \partial q/\partial\theta^F$ amplifies the relative
parameter precision $\sqrt{\mathrm{tol}}$ left by the optimizer,
so the bootstrap never resolves Cauer values more finely than the
conversion delivers them.

For each bootstrap sample, we fit the perturbed data twice, once
freely and once pinned to the original optimum along $\nu$ by
solving~\eqref{eq:manifold-optimization-problem} with $h = 0$.
The $95$th percentile of the loss differences
$\mathcal{L}^{*}_{\mathrm{pinned}} - \mathcal{L}^{*}_{\mathrm{free}}$
over many samples is the threshold $\Delta\mathcal{L}_{95}$.
Being empirical, it adapts to the nonlinearity of the model,
the sample size, \revision{and the magnitude of the noise at each
time $t_j$.
It does not adapt to correlation between samples, which the sign
flip removes.
Section~\ref{sec:noise_models} evaluates the calibration under
correlated, time-varying, and measured noise.}

%% file: figures/profile_likelihood_nu.tex
\definecolor{tightnessgreen}{HTML}{9BC99B}%
\begin{tikzpicture}[>=Stealth, thick]
  \fill[tightnessgreen, fill opacity=0.4] (-1.85,0) rectangle (2.7,3.7);

  \draw[->] (-2.3,0) -- (3.3,0) node[right] {$h$};
  \draw[->] (-2.3,0) -- (-2.3,3.8) node[above right] {$\Delta\mathcal{L}(h)$};

  \draw[domain=-1.95:3.15, samples=200, smooth, variable=\h]
     plot (\h, {0.65*(\h)^2 - 0.12*(\h)^3});

  \draw[dashed] (-2.3,2.0) -- (2.73,2.0) node[right] {$\Delta\mathcal{L}_{95}$};

  \draw[densely dotted] (-1.55,0) -- (-1.55,2.0);
  \draw[densely dotted] (2.33,0) -- (2.33,2.0);
  \node[below] at (-1.55,0) {$h_-$};
  \node[below] at (2.33,0) {$h_+$};

  \fill (0,0) circle (2pt);
  \node[below] at (0,0) {$0$};
\end{tikzpicture}

%% file: 5_optimal_layer_count.tex
\section{Optimal Layer Count} \label{sec:optimal-layer-count}

Checking the identifiability criterion of
Section~\ref{sec:identifiable-criteria} over a range of layer
counts $k$ typically leaves several admissible candidates.
\revision{The test does not rank them.}
We propose choosing
the one that minimizes the Bayesian
information criterion (BIC)~\cite{Schwarz1978}
\begin{equation} \label{eq:bic}
   \mathrm{BIC} = n \ln(\mathcal{L}/n) + p \ln n,
\end{equation}
where $n$ is the number of samples, $\mathcal{L}$ the minimized
loss~\eqref{eq:foster-loss-function}, and $p = 2k-1$ the dimension
of the parameter vector $\theta^F$.
The first term rewards accuracy \revision{and} the second penalizes complexity,
so an added layer must lower the loss enough to pay for its two
parameters.

\revision{On noise-free data, several layer counts reproduce the
impedance to the precision of the optimizer.
The differences between their losses are numerical errors.
For these fits, our implementation therefore replaces the loss
in~\eqref{eq:bic} by its rounding floor, so the BIC selects the one
with the fewest layers.
This follows the discrepancy principle of regularization
theory~\cite{Engl1996, Hansen1998}, with the rounding floor in place
of the noise level.}

We stress that verifying identifiability is essential.
\revision{Without the test, the BIC} can select a Cauer network that
reproduces the impedance data well but predicts unphysical
through-power, as the experiments of Section~\ref{sec:experiments}
show.

%% file: 6_experiments.tex
\newcommand{\tableScale}{0.8}

\newcommand{\tableNote}[1]{\par\smallskip\parbox{\columnwidth}{\footnotesize #1}}

\section{Experiments} \label{sec:experiments}

\subsection{Noiseless Data}

The first experiment tests \revision{our algorithm} on noise-free data.
As ground truth we take the seven-layer Cauer network of an IGBT
module, computed in~\cite{Ma2016} from the physical material
stack of a real device.
We evaluate its impedance curve $Z_{\mathrm{th}}(t)$
via~\eqref{eq:foster-t} on $250$ time samples and run the
algorithm on the synthetic data.
Table~\ref{tab:aalborg_ladder} compares the \revision{computed} network
with the truth.
The fit \revision{yields a six-layer network. Even though our algorithm is designed to compute identifiable
  equivalent Cauer parameters and not to recover physical material parameters,
  this network seemingly merges} the adjacent
copper and base-solder stages into a single equivalent layer.
Despite using one layer fewer, it reproduces the cumulative sums
$\sum_i R_i$ and $\sum_i C_i$ to within $0.1\%$.
A coupled heat sink or ambient model therefore sees the same
junction-temperature rise per watt and the same thermal mass as
the true module.

\begin{table}[!tb]
\caption{Ground truth and recovered network for the noiseless
IGBT experiment. Shading marks \revision{layers that appear to be merged in our recovered network}.}
\label{tab:aalborg_ladder}
\centering
\scalebox{\tableScale}{%

\input{figures/synthetic/aalborg_igbt/ladder_compare_table.tex}}
\end{table}

\revision{Table~\ref{tab:bic_f_values} lists the BIC and the looseness
for each layer count.
The fits with six or more layers reproduce the impedance to the
precision of the optimizer.
Among them, the BIC selects the one with the fewest layers, as
Section~\ref{sec:optimal-layer-count} explains.
The identifiability test rejects the fits with seven and eight layers,
since their looseness exceeds the tolerance.}
Our algorithm therefore returns the six-layer network.
In Section~\ref{sec:recover_noisy}, we show on a second benchmark
that over-resolved fits mispredict the through-power despite
matching the impedance well.

\begin{table}[!tb]
\caption{Selection diagnostics for the noiseless IGBT
experiment.}
\label{tab:bic_f_values}
\centering
\scalebox{\tableScale}{%

\input{figures/synthetic/aalborg_igbt/bic_f_table.tex}}
\tableNote{\revision{%
$\Delta$BIC is the BIC~\eqref{eq:bic} relative to its minimum over
$k$~\cite{KassRaftery1995}. A fit is identifiable when its
looseness stays below the tolerance of $1.3$.}}
\end{table}

Converting the true ladder into its Foster
form~\eqref{eq:foster-s} reveals why no identifiable fit can
recover the seventh layer.
One of the seven $(R^F_i, \tau_i)$ pairs in
Table~\ref{tab:aalborg_igbt_residues} has a residue $R^F_i$ so
small that its mode contributes to $Z_{\mathrm{th}}(t)$
at the level of double-precision roundoff.
The data therefore constrain at most six Foster modes, even without
noise.

\begin{table}[!tb]
\caption{Exact Foster equivalent of the true IGBT ladder.
  Shading marks the roundoff-level residue.}
\label{tab:aalborg_igbt_residues}
\centering
\scalebox{\tableScale}{%

\input{figures/synthetic/aalborg_igbt/truth_residues_table.tex}}
\end{table}

\subsection{Noisy Data}
\label{sec:recover_noisy}

\revision{The second experiment tests our algorithm on noisy data.
As ground truth we take the seven-layer Cauer network of a SiC
MOSFET from the $20\,^{\circ}\mathrm{C}$ column of Table~III
in~\cite{Chen2021}.}
This network is chosen because the noiseless fit recovers all
seven layers exactly.
Any reduction in the selected layer count is therefore
attributable to noise.
We synthesize $Z_{\mathrm{th}}(t)$ as before and add
i.i.d.\ Gaussian noise with standard deviation
$\sigma = 10^{-5}\,R_{\mathrm{total}}$.
\revision{Real measurement noise need not be uniform in time, nor
independent across samples.
We relax both assumptions in Section~\ref{sec:noise_models}.}
The algorithm selects $k=6$, one layer fewer
than the physical count.

The noise is deliberately small.
For the module at hand it corresponds to a few
$\mu\mathrm{K/W}$, more than an order of magnitude below the
resolution of laboratory-grade thermal-transient equipment such
as T3Ster~\cite{T3SterManual}.
The experiment therefore probes the simulation-precision regime.
The sweep of Section~\ref{sec:impact_noise_level} below will
raise $\sigma$ to levels typical of real measurements.

\begin{figure}[!tb]
\centering
\includegraphics[width=\columnwidth]{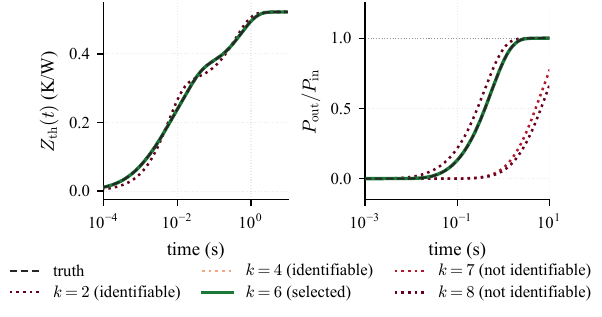}
\caption{Step impedance $Z_{\mathrm{th}}(t)$ (left) and
through-power response $P_{\mathrm{out}}/P_{\mathrm{in}}$ (right)
of the true network and the recovered fits for the noisy SiC
MOSFET experiment. Only the selected fit tracks the through-power
of the ground truth. The over-resolved fits saturate nearly two
decades late, a failure the impedance does not reveal.}
\label{fig:sic_noisy_overfit}
\end{figure}

Fig.~\ref{fig:sic_noisy_overfit} compares the selected $k=6$
network with under-resolved and over-resolved fits.
Starting from $k=4$, all reproduce $Z_{\mathrm{th}}(t)$ closely.
The through-power response
\begin{equation} \label{eq:through-power-response}
   \varphi(t) = \frac{P_{\mathrm{out}}(t)}{P_{\mathrm{in}}}
\end{equation}
\revision{is the fraction of the applied power that leaves the device
at time $t$.}
Only the selected fit tracks the ground truth.
The over-resolved fits saturate nearly two decades late,
while the under-resolved fits saturate early, with too few thermal
masses to hold back the flow.
\revision{The identifiability test} rejects the over-resolved fits.

Table~\ref{tab:sic_noisy_overfit} compares the selected fit with
the rejected $k=7$ over-fit.
The first six layers of the two networks agree to within
$\sim\!1\%$.
The over-fit differs only by a spurious layer with a small
resistance and a huge capacitance.
That capacitance soaks up the heat flow before it can leave the
network, so the predicted output power stalls until the
capacitance is charged.
This is the delayed saturation in
Fig.~\ref{fig:sic_noisy_overfit}.

\begin{table}[!tb]
\caption{Cauer parameters for the noisy SiC MOSFET experiment.
Shading marks the spurious layer.}
\label{tab:sic_noisy_overfit}
\centering
\scalebox{\tableScale}{%

\input{figures/synthetic/aalborg_sic/noisy_overfit_table.tex}}
\end{table}

Table~\ref{tab:sic_noisy_bic_f} reports the selection
diagnostics.
\revision{As in the noiseless experiment, the BIC is lowest at
$k=6$, and the identifiability test rejects the fits with more
layers.
Their looseness is infinite, since the noise leaves at least one of
their Cauer parameters unbounded.}

\begin{table}[!tb]
\caption{Selection diagnostics for the noisy SiC MOSFET
experiment.}
\label{tab:sic_noisy_bic_f}
\centering
\scalebox{\tableScale}{%
  \setlength{\tabcolsep}{4pt}%

\input{figures/synthetic/aalborg_sic/noisy_bic_f_table.tex}}
\tableNote{\revision{%
Columns as in Table~\ref{tab:bic_f_values}. $\infty$ marks a fit
with a parameter the data leave unbounded.}}
\end{table}

\subsection{Impact of the Noise Level}
\label{sec:impact_noise_level}

\begin{figure}[!tb]
\centering
\includegraphics[width=\columnwidth]{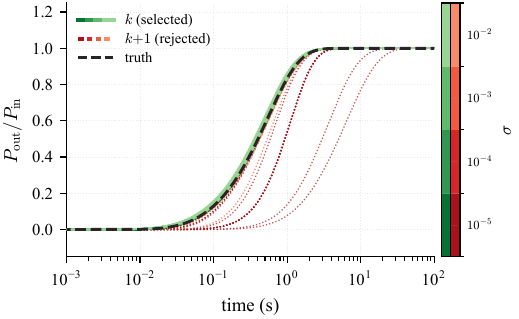}
\caption{\revision{Through-power response
$P_{\mathrm{out}}/P_{\mathrm{in}}$ of the selected fits with $k$ layers
and the rejected fits with $k+1$ layers on $100$ noise realizations at
each of four noise levels $\sigma$.}}
\label{fig:sic_noisy_overlay_pout}
\end{figure}

The third experiment sweeps the noise level on the same
benchmark over four logarithmically spaced values of $\sigma$.
Table~\ref{tab:sic_noisy_sigma_sweep} reports the selected layer
counts, which fall monotonically as $\sigma$ grows.
Noisier data support fewer identifiable layers.
\revision{Fig.~\ref{fig:sic_noisy_overlay_pout} overlays the
through-power responses $\varphi$.}
The selected fits track the ground truth at every noise level.
\revision{The rejected fits can saturate late, as in
Fig.~\ref{fig:sic_noisy_overfit}.}

\begin{table}[!tb]
\caption{Selected layer count per noise level for the SiC MOSFET
experiment.}
\label{tab:sic_noisy_sigma_sweep}
\centering
\scalebox{\tableScale}{%

\input{figures/synthetic/aalborg_sic/noisy_sigma_table.tex}}
\tableNote{\revision{%
Our algorithm selects the same layer count on all realizations of a
level.}}
\end{table}

We quantify the risk of a \revision{wrong through-power} prediction
when layers are added beyond the count selected by our
algorithm.
\revision{A fit has a \emph{large deviation} when its through-power
response~\eqref{eq:through-power-response} differs from the ground
truth by more than $30\%$ of the applied power at some instant.
Table~\ref{tab:sic_noisy_failure_rates} shows that no selected fit has
a large deviation.
The risk appears with the first excess layer and rises steeply with
each further one.}

\begin{table}[!tb]
  \caption{\revision{Fits with excess layers and a large through-power
  deviation.}}
  \label{tab:sic_noisy_failure_rates}
  \centering
  \scalebox{\tableScale}{%

\input{figures/synthetic/aalborg_sic/noisy_failure_rate_table.tex}  }
  \tableNote{\revision{%
  The counts include all four noise levels. Fits whose conversion into
  a Cauer network fails are not counted.}}
\end{table}

\revision{The impedance does not reveal which $k+1$ fits have a large
deviation, because all $k+1$ fits at the same noise level have
comparable loss~\eqref{eq:foster-loss-function}.}
The identifiability test, by contrast, rejects the $k+1$ fit on
every realization in the sweep.
It \revision{thus catches every fit with a large deviation}, at the
cost of also rejecting those whose through-power happens to remain
benign.
This conservatism is necessary.
The benign fits produced the right through-power by chance, and
the data cannot distinguish them from \revision{those with a large
deviation} in advance.
\revision{Without the identifiability test, the BIC~\eqref{eq:bic}
selects more layers than our algorithm on $\sicBicOnlyDeeper$ of the
$\sicBicOnlyTrials$ realizations.
On $\sicBicOnlyCatastrophic$ of these realizations, the BIC fit has a
large deviation.
The worst one deviates by $\sicBicOnlyWorstPercent\%$.}

\subsection{\revision{Alternative Noise Models}}
\label{sec:noise_models}

\revision{
We repeat the sweep of Section~\ref{sec:impact_noise_level} with five
different noise models (Table~\ref{tab:sic_noise_models}).
They cover correlated, time-varying, and measured noise.
We scale each model so that its root-mean-square value over the
samples equals $\sigma$.
We test $\sigma = 10^{-3}\,R_{\mathrm{total}}$, the level at which the
measured T3Ster traces in Section~\ref{sec:measured_data} scatter around their fits, and
$\sigma = 10^{-2}\,R_{\mathrm{total}}$ as a stress case.
}

\revision{
Under every noise model, the through-power of the fits selected by
our algorithm deviates from the ground truth by at most
$\sicNoiseGateWorstPercent\%$ of the applied power.
With the measured noise, our algorithm selects the same layer counts as
with i.i.d.\ noise.
With the other models, it sometimes selects one layer more, mostly
under strong correlation and under noise proportional to
$Z_{\mathrm{th}}(t)$.
Without the identifiability test, the BIC selects a fit with a large through-power
deviation on up to $\sicNoiseBicCatastrophicMaxPercent\%$ of the
realizations under correlated noise.
}

\begin{table}[!tb]
  \caption{\revision{Selected layer count $k$ under alternative noise
  models.}}
  \label{tab:sic_noise_models}
  \centering
  \scalebox{\tableScale}{%

\input{figures/synthetic/aalborg_sic/noise_models_table.tex}  }
  \tableNote{\revision{%
  AR(1) is white noise filtered by a first-order low-pass filter, with
  correlation $\rho$ between neighboring samples. The standard
  deviation of the model $\propto t^{-1/2}$ is constant over the first
  decade of the record and then decays as $t^{-1/2}$. Such noise arises
  when a recorder samples at a constant rate and averages the samples
  within each logarithmic time step. The measured residual comes from a
  fit to the T3Ster trace \textit{LED\_1} of
  Section~\ref{sec:measured_data}.}}
\end{table}

\subsection{Application to Measured Data}
\label{sec:measured_data}

The \revision{following} experiment runs the algorithm on
\revision{four} measured \revision{traces}.
\revision{\textit{LED\_1} and \textit{LED\_2} are two T3Ster traces
from the PyRth code base~\cite{ZiegelerPyRth2025, Ziegeler2022}.
\textit{MOSFET\_dry} and \textit{MOSFET\_tim} are the two traces of the
MOSFET example in JESD51-14~\cite{JESD51-14}.}
Unlike the synthetic experiments, these have no ground truth to
compare against.

\begin{figure}[!tb]
\centering
\includegraphics[width=\columnwidth]{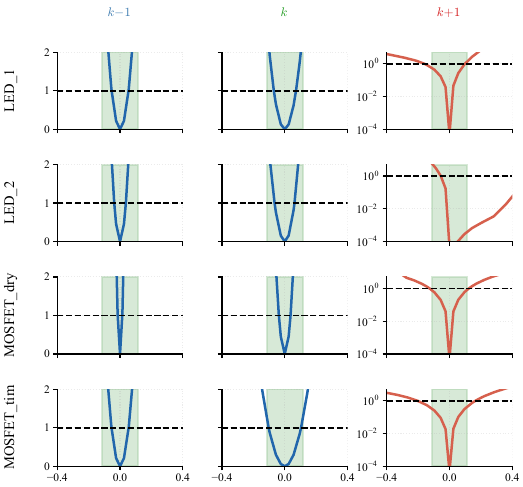}
\caption{
Profile loss increment~\eqref{eq:profile-trace} along the least
identifiable \revision{Cauer parameter, normalized by its}
threshold $\Delta\mathcal{L}_{95}$, against the displacement in
decades.
$k$ is the selected layer count.
The dashed line marks the threshold, the green band the
tightness window~\eqref{eq:tightness-window}.
\revision{With $k+1$ layers, the looseness exceeds the tolerance.}}
\label{fig:pyrth_gate_profiles_table}
\end{figure}

\revision{Our algorithm selects $k=6$ for the two LEDs and
\textit{MOSFET\_tim}, and $k=5$ for \textit{MOSFET\_dry}.
Fig.~\ref{fig:pyrth_gate_profiles_table} shows the corresponding
profiles.}
\revision{Without the identifiability test, the BIC~\eqref{eq:bic}
selects \pyrthBicOnlyLayers{} layers on every trace.
For the two MOSFET traces, the through-power of the
\pyrthBicOnlyLayers{}-layer fits differs from that of the selected fits
by up to \pyrthBicOnlyPoutDeviationMosfetDry{} of the applied power.}

A direct comparison against PyRth's output is not meaningful.
Our algorithm fits a lumped Cauer ladder with $k$ poles, whereas
PyRth's optimization-based network identification represents the
device as a piecewise uniform RC line~\cite{Ziegeler2021b},
evaluated in closed form in the Laplace domain.
Each section of the line carries infinitely many poles, so no
finite ladder reproduces it exactly.
The two models are equally legitimate but not interchangeable.
Using the line in a lumped circuit simulation would first
require discretizing it into a finite ladder, and the choice of
its depth is the question our algorithm answers.
\revision{Section~\ref{sec:comparison_nid} instead compares our
algorithm with NID on Cauer ladders of known structure.}

\subsection{\revision{Comparison with Network Identification by Deconvolution}}
\label{sec:comparison_nid}

\revision{
NID is a method to estimate a structure function from an impedance.
Zhang et al.~\cite{Zhang2024} benchmark conventional NID and an
$\ell_1$-regularized variant on the step responses of four known
Cauer ladders.
They report the number of layers each method finds and the
accuracy of the estimated layer boundaries~\cite[Table~I]{Zhang2024}.
We run our algorithm on the same ladders and present the results
in Table~\ref{tab:nid_zhang}.
}

\revision{
The comparison is limited to the identification of a known ladder.
NID is designed to analyze the inner structure of a device, for
example to detect defects or to determine the junction-to-case
resistance~\cite{Zhang2024, JESD51-14}.
The ladders recovered in Tables~\ref{tab:aalborg_ladder}
and~\ref{tab:nid_zhang} suggest that our algorithm could support this
analysis, but we have not pursued this direction further.
}

\revision{
On noise-free data, our algorithm recovers all four ladders to solver
precision.
The relative error of the layer boundaries reaches $11\%$ with
conventional NID and $1\%$ with the $\ell_1$-regularized variant.
Conventional NID underestimates the number of layers by one in
cases~2 and~3.
The benchmark favors our algorithm, since it fits the same lumped model
that generated the data.
}

\begin{table}[!tb]
  \caption{\revision{Comparison with NID on the four ladders
  of~\cite{Zhang2024}.}}
  \label{tab:nid_zhang}
  \centering
  \scalebox{\tableScale}{%

\input{figures/synthetic/zhang2024/comparison_table.tex}  }
  \tableNote{\revision{%
  The NID values come from~\cite[Table~I]{Zhang2024}.
  We evaluate the step responses of the ladders at the sample times of
  \textit{LED\_1} between $1\,\mu\mathrm{s}$ and $10\,\mathrm{s}$.
  The noisy step responses contain the measured residual of
  \textit{LED\_1} scaled to the total resistance of each ladder.
  The relative error is the largest gap in cumulative resistance between
  a true layer boundary and the nearest estimated one.
  It is given in percent of the total resistance.}}
\end{table}

\revision{
Zhang et al.\ report the effect of noise on NID only in figures.
Table~\ref{tab:nid_zhang} therefore has no NID rows with noise.
With the measured residual of \textit{LED\_1} added, our algorithm
still finds the true number of layers on every ladder.
Layers~3 and~4 of case~3 have nearly equal time constants,
$\zhangCaseThreeTauFirst$ and $\zhangCaseThreeTauSecond\,\mathrm{ms}$.
The fit shifts $\zhangCaseThreeMoved\,\mathrm{mK/W}$ of resistance from
layer~4 to layer~3.
Its step response differs from that of the true ladder by less than
the noise, and its through-power by at most
$\zhangCaseThreeThroughPowerDeviation\%$ of the applied power.
}

\revision{
Without the identifiability test, the BIC~\eqref{eq:bic} selects one
layer too many on \zhangBicOnlyDeeper{} of the four noisy ladders.
The through-power of the BIC fits deviates from that of the true ladder
by up to $\zhangBicOnlyWorstPercent\%$ of the applied power.
Our algorithm rejects them, since their looseness of
$\zhangBicOnlyLoosenessMin$ to $\zhangBicOnlyLoosenessMax$ exceeds the
tolerance.
}

\subsection{\revision{Sensitivity to the Tolerance}}
\label{sec:tolerance_sensitivity}

\revision{
To motivate our tolerance of $1.3$, we vary it from $1.05$ to $3$ on
two benchmarks.
The first is the SiC benchmark at $\sigma = 10^{-2}\,R_{\mathrm{total}}$
with $100$ noise realizations.
The second is case~3 of Section~\ref{sec:comparison_nid} with $20$
noise realizations, obtained by circularly shifting the measured
\textit{LED\_1} residual in time.
}

\begin{figure}[!tb]
\centering
\subfloat[\revision{SiC benchmark with i.i.d.\ Gaussian noise at
$\sigma = 10^{-2}\,R_{\mathrm{total}}$.}]{\label{fig:tolerance_sweep_sic}%
  \includegraphics[width=\columnwidth]{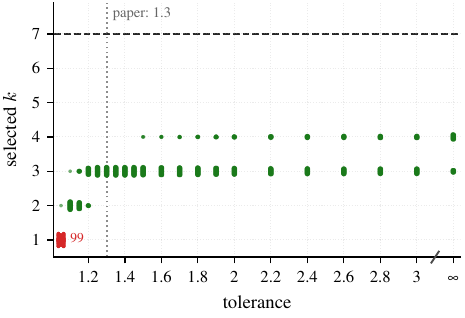}}
\\
\subfloat[\revision{Case~3 of~\cite{Zhang2024} with the measured noise
of the \textit{LED\_1} trace.}]{\label{fig:tolerance_sweep_zhang}%
  \includegraphics[width=\columnwidth]{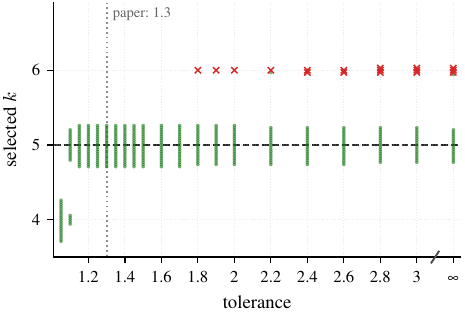}}
\caption{\revision{Selected layer count against the tolerance.
Each marker is one realization, and markers with the same layer count
are spread out.
The dashed line marks the true layer count.
The tolerance $\infty$ removes the tightness window.
Only statistical boundedness is then tested.
Red crosses indicate fits with through-power deviating from the ground
truth by more than $30\%$ of the applied power.}}
\label{fig:tolerance_sweep}
\end{figure}

\revision{
Fig.~\ref{fig:tolerance_sweep_sic} shows that our algorithm selects
fewer layers on the SiC benchmark as the tolerance shrinks.
At $1.05$, it selects a single layer on nearly all realizations.
Like the under-resolved fits of Section~\ref{sec:recover_noisy}, the
one-layer fits have too few thermal masses to hold back the heat flow.
Their through-power deviates from the ground truth by $87\%$ of the
applied power.
}

\revision{
Fig.~\ref{fig:tolerance_sweep_zhang} shows that on case~3, a looser
tolerance can admit a sixth layer that fits the slow component of the
measured noise.
Like the spurious layer of Section~\ref{sec:coupling}, it can delay
the heat flow.
Without the tightness window, our algorithm accepts the sixth layer on
four of the $20$ realizations.
With a tolerance of $1.3$, the tightness window rejects it on every
realization.
}

\revision{
On both benchmarks, our algorithm selects the same layer counts with
any tolerance from $1.25$ to $1.45$ as with $1.3$.
From $1.1$ to $1.7$, the selected layer counts change, but no fit has
a large deviation.
Any tolerance in this wider range is therefore a reasonable choice on
these benchmarks.
}

%% file: figures/synthetic/aalborg_igbt/ladder_compare_table.tex
\begin{tabular}{l c c | c c}
\hline
\multicolumn{3}{c|}{\textsc{\textbf{ground truth}}} & \multicolumn{2}{c}{\textsc{\textbf{recovered network}}} \\
\cmidrule(lr){1-3}\cmidrule(lr){4-5}
material & $R_i\;(\mathrm{K/W})$ & $C_i\;(\mathrm{J/K})$ & $R_i\;(\mathrm{K/W})$ & $C_i\;(\mathrm{J/K})$ \\
\hline
chip (Si) & $1.94\!\cdot\!10^{-2}$ & $1.02\!\cdot\!10^{-1}$ & $1.94\!\cdot\!10^{-2}$ & $1.02\!\cdot\!10^{-1}$ \\
chip solder & $3.40\!\cdot\!10^{-3}$ & $1.79\!\cdot\!10^{-2}$ & $3.40\!\cdot\!10^{-3}$ & $1.79\!\cdot\!10^{-2}$ \\
Cu (DBC top) & $4.00\!\cdot\!10^{-3}$ & $2.09\!\cdot\!10^{-1}$ & $4.00\!\cdot\!10^{-3}$ & $2.09\!\cdot\!10^{-1}$ \\
Al$_2$O$_3$ (DBC) & $1.73\!\cdot\!10^{-1}$ & $5.12\!\cdot\!10^{-1}$ & $1.74\!\cdot\!10^{-1}$ & $5.12\!\cdot\!10^{-1}$ \\
\cellcolor{gray!30}Cu (DBC bot) & \cellcolor{gray!30}$3.00\!\cdot\!10^{-3}$ & \cellcolor{gray!30}$2.73\!\cdot\!10^{-1}$ & \cellcolor{gray!30} & \cellcolor{gray!30} \\
\cellcolor{gray!30}base solder & \cellcolor{gray!30}$4.80\!\cdot\!10^{-3}$ & \cellcolor{gray!30}$5.17\!\cdot\!10^{-2}$ & \cellcolor{gray!30}\multirow{-2}{*}{$7.24\!\cdot\!10^{-3}$} & \cellcolor{gray!30}\multirow{-2}{*}{$3.23\!\cdot\!10^{-1}$} \\
Cu baseplate & $2.09\!\cdot\!10^{-2}$ & $4.09$ & $2.09\!\cdot\!10^{-2}$ & $4.09$ \\
\hline
Total & $2.29\!\cdot\!10^{-1}$ & $5.26$ & $2.29\!\cdot\!10^{-1}$ & $5.25$ \\
\hline
\end{tabular}

%% file: figures/synthetic/aalborg_igbt/bic_f_table.tex
\begin{tabular}{lcccccccc}
\toprule
$k$ & $1$ & $2$ & $3$ & $4$ & $5$ & $6$ & $7$ & $8$ \\
\midrule
$\Delta$BIC & $6124$ & $5056$ & $3909$ & $2427$ & $1441$ & $0$ & $10$ & $21$ \\
looseness & $1.00$ & $1.00$ & $1.26$ & $1.00$ & $1.12$ & $1.16$ & $2.96$ & $2.99$ \\
identifiable & $\checkmark$ & $\checkmark$ & $\checkmark$ & $\checkmark$ & $\checkmark$ & $\checkmark$ & $\times$ & $\times$ \\
\bottomrule
\end{tabular}

%% file: figures/synthetic/aalborg_igbt/truth_residues_table.tex
\begin{tabular}{lcccc}
\toprule
$i$ & $1$ & $2$ & $3$ & $4$ \\
\midrule
$\tau_i\,(\mathrm{s})$ & $4.8\cdot 10^{-5}$ & $8.9\cdot 10^{-5}$ & $5.5\cdot 10^{-4}$ & $2.0\cdot 10^{-3}$ \\
$R^F_i\,(\mathrm{K/W})$ & $1.6\cdot 10^{-6}$ & \cellcolor{gray!30}$2.5\cdot 10^{-15}$ & $2.1\cdot 10^{-4}$ & $1.8\cdot 10^{-4}$ \\
\midrule
$i$ & $5$ & $6$ & $7$ &  \\
\midrule
$\tau_i\,(\mathrm{s})$ & $2.3\cdot 10^{-3}$ & $7.5\cdot 10^{-2}$ & $1.9\cdot 10^{-1}$ &  \\
$R^F_i\,(\mathrm{K/W})$ & $1.8\cdot 10^{-2}$ & $1.5\cdot 10^{-2}$ & $1.9\cdot 10^{-1}$ &  \\
\bottomrule
\end{tabular}

%% file: figures/synthetic/aalborg_sic/noisy_overfit_table.tex
\begin{tabular}{c c | c c | c c}
\hline
\multicolumn{2}{c|}{\textsc{\textbf{ground truth}}} & \multicolumn{2}{c|}{\textsc{\textbf{selected fit}}} & \multicolumn{2}{c}{\textsc{\textbf{over-resolved fit}}} \\
\cmidrule(lr){1-2}\cmidrule(lr){3-4}\cmidrule(lr){5-6}
$R_i\;(\mathrm{K/W})$ & $C_i\;(\mathrm{J/K})$ & $R_i\;(\mathrm{K/W})$ & $C_i\;(\mathrm{J/K})$ & $R_i\;(\mathrm{K/W})$ & $C_i\;(\mathrm{J/K})$ \\
\hline
$5.57\!\cdot\!10^{-2}$ & $8.20\!\cdot\!10^{-3}$ & $5.63\!\cdot\!10^{-2}$ & $8.20\!\cdot\!10^{-3}$ & $5.63\!\cdot\!10^{-2}$ & $8.20\!\cdot\!10^{-3}$ \\
$6.28\!\cdot\!10^{-2}$ & $3.63\!\cdot\!10^{-3}$ & $6.41\!\cdot\!10^{-2}$ & $3.75\!\cdot\!10^{-3}$ & $6.41\!\cdot\!10^{-2}$ & $3.75\!\cdot\!10^{-3}$ \\
$7.30\!\cdot\!10^{-2}$ & $1.50\!\cdot\!10^{-2}$ & $8.48\!\cdot\!10^{-2}$ & $1.62\!\cdot\!10^{-2}$ & $8.47\!\cdot\!10^{-2}$ & $1.62\!\cdot\!10^{-2}$ \\
$5.64\!\cdot\!10^{-2}$ & $2.14\!\cdot\!10^{-2}$ & $6.37\!\cdot\!10^{-2}$ & $3.22\!\cdot\!10^{-2}$ & $6.37\!\cdot\!10^{-2}$ & $3.21\!\cdot\!10^{-2}$ \\
$3.90\!\cdot\!10^{-2}$ & $5.26\!\cdot\!10^{-2}$ & $9.87\!\cdot\!10^{-2}$ & $1.08\!\cdot\!10^{-1}$ & $9.88\!\cdot\!10^{-2}$ & $1.08\!\cdot\!10^{-1}$ \\
$8.11\!\cdot\!10^{-2}$ & $8.46\!\cdot\!10^{-2}$ & $1.55\!\cdot\!10^{-1}$ & $3.35$ & $1.55\!\cdot\!10^{-1}$ & $3.35$ \\
$1.54\!\cdot\!10^{-1}$ & $3.34$ &  & & \cellcolor{gray!30}$5.03\!\cdot\!10^{-6}$ & \cellcolor{gray!30}$1.27\!\cdot\!10^{6}$ \\
\hline
\end{tabular}

%% file: figures/synthetic/aalborg_sic/noisy_bic_f_table.tex
\begin{tabular}{lccccccccc}
\toprule
$k$ & $1$ & $2$ & $3$ & $4$ & $5$ & $6$ & $7$ & $8$ & $9$ \\
\midrule
$\Delta$BIC & $3056$ & $2564$ & $1920$ & $1175$ & $547$ & $0$ & $2$ & $6$ & $13$ \\
looseness & $1.00$ & $1.00$ & $1.00$ & $1.00$ & $1.01$ & $1.05$ & $\infty$ & $\infty$ & $\infty$ \\
identifiable & $\checkmark$ & $\checkmark$ & $\checkmark$ & $\checkmark$ & $\checkmark$ & $\checkmark$ & $\times$ & $\times$ & $\times$ \\
\bottomrule
\end{tabular}

%% file: figures/synthetic/aalborg_sic/noisy_sigma_table.tex
\begin{tabular}{l c c c c}
\toprule
$\sigma / R_{\mathrm{total}}$ & $10^{-5}$ & $10^{-4}$ & $10^{-3}$ & $10^{-2}$ \\
\midrule
$k$ selected & $6$ & $5$ & $4$ & $3$ \\
\bottomrule
\end{tabular}

%% file: figures/synthetic/aalborg_sic/noisy_failure_rate_table.tex
\begin{tabular}{c c c}
\toprule
order & deviation $>30\%$ & rate \\
\midrule
$k_{\mathrm{sel}}$ & $0/400$ & $0\%$ \\
$k_{\mathrm{sel}} + 1$ & $8/399$ & $2\%$ \\
$k_{\mathrm{sel}} + 2$ & $81/373$ & $22\%$ \\
$k_{\mathrm{sel}} + 3$ & $137/302$ & $45\%$ \\
\bottomrule
\end{tabular}

%% file: figures/synthetic/aalborg_sic/noise_models_table.tex
\begin{tabular}{l l cc}
\toprule
 & & $\sigma / R_{\mathrm{total}} = 10^{-3}$ & $\sigma / R_{\mathrm{total}} = 10^{-2}$ \\
\midrule
i.i.d. & Gaussian & $4$ & $3$ \\
\cmidrule{1-4}
\multirow{2}{*}{correlated} & AR(1), $\rho = 0.5$ & $4$--$5$ & $3$--$4$ \\
 & AR(1), $\rho = 0.9$ & $4$--$5$ & $3$--$4$ \\
\cmidrule{1-4}
\multirow{2}{*}{time-varying} & $\propto Z_{\mathrm{th}}(t)$ & $4$--$5$ & $3$--$4$ \\
 & $\propto t^{-1/2}$ & $4$ & $3$--$4$ \\
\cmidrule{1-4}
measured & \textit{LED\_1} residual & $4$ & $3$ \\
\bottomrule
\end{tabular}

%% file: figures/synthetic/zhang2024/comparison_table.tex
\begin{tabular}{l cccc}
\toprule
 & Case 1 & Case 2 & Case 3 & Case 4 \\
\midrule
\multicolumn{5}{c}{\cellcolor{gray!15}Number of layers} \\
\quad true ladder & 3 & 3 & 5 & 5 \\
\quad conventional NID & 3 & 2 & 4 & 5 \\
\quad $\ell_1$ NID & 3 & 3 & 5 & 5 \\
\quad ours, noise-free & 3 & 3 & 5 & 5 \\
\quad ours, with noise & 3 & 3 & 5 & 5 \\
\midrule
\multicolumn{5}{c}{\cellcolor{gray!15}Relative error (\%)} \\
\quad conventional NID & $8.9$ & $9.9$ & $9.1$ & $11.2$ \\
\quad $\ell_1$ NID & $0.2$ & $0.4$ & $0.6$ & $1.0$ \\
\quad ours, noise-free & $7\times10^{-12}$ & $1\times10^{-10}$ & $1\times10^{-8}$ & $3\times10^{-10}$ \\
\quad ours, with noise & $0.074$ & $0.028$ & $3.3$ & $0.075$ \\
\bottomrule
\end{tabular}

%% file: 7_conclusion.tex
\section{Conclusion}

\revision{A Cauer network can reproduce the thermal impedance of a
device well, yet mispredict the through-power.}
We have \revision{proposed a method that verifies that the number of
layers is supported by the data.
We use profile likelihood to test whether the parameters of a
candidate network are identifiable.
Among the identifiable networks, we select the one with the lowest
Bayesian information criterion (BIC).
The method applies to any device whose thermal impedance has been
measured or simulated until it reaches steady state.}

\revision{Our algorithm implements the method with design choices that
we found reliable in practice, such as the bootstrap calibration of
the confidence threshold and the parameterization of the fit.
On our synthetic benchmarks, no network selected by our algorithm
led to large through-power errors.}

\revision{Profile likelihood is appealing, because expert judgment
enters through a tolerance that is interpretable in units of the
quantities of interest.
We chose $30\%$, and our experiments show that this choice is not
critical.
Direct fitting avoids the deconvolution and its regularization.
Together with a good optimizer, profile likelihood makes it a
competitive alternative to NID for identifying Cauer networks.}

\revision{Existing thermal networks with unphysically large
capacitances can be replaced by applying our algorithm to their
impedance.}
The algorithm is available in PLECS~\cite{plecs_manual}.